# Activated Cellulose-Enabled Multilayer Fluorinated Polyimide Film for High-Temperature Energy Storage

Yao Su[a], Xin Yang[b], Yongbo Fan[c,] *, Weijia Wang[a,] *, Huiqing Fan[a,] *

[a] State Key Laboratory of Solidification Processing, School of Materials Science and Engineering, Northwestern Polytechnical University, Xi'an 710072, China

[b] School of Chemistry and Chemical Engineering, Shaanxi University of Science and Technology, Xi'an 710021, China

[c] Department of Applied Physics, The Hong Kong Polytechnic University, Hong Kong 100872, China

*Corresponding authors.

*E-mail addresses*: fanybmail@163.com (Dr. Y. B. Fan); weijia.wang@nwpu.edu.cn (Dr. W. Wang); hqfan@nwpu.edu.cn (Prof. H. Q. Fan)

# Abstract

High-temperature polymer dielectrics are attractive for capacitive energy storage, yet their performance is often constrained by the trade-off between relative permittivity and breakdown strength. Here, a functional trilayer film is developed using cellulose-fluorinated polyimide shield and $KNbO_3$/fluorinated polyimide core to improve polarization and high-field insulation simultaneously. Hydrogen-bonding interactions between cellulose and FPI improve the thermomechanical stability, while the $KNbO_3$ platelets enhance dielectric polarization. Meanwhile, the multilayer interfaces redistribute the local electric field and retard electrical-tree propagation. The optimized trilayer film delivers a discharged energy density 4.53 J $cm^{-3}$ at 200°C, with the charge-discharged efficiency ⩾90% at 100 Hz. This work offers a feasible route toward capacitive energy storage for next generation power electronics.

# 1. Introduction

Film capacitors have become indispensable for high-temperature applications, particularly under harsh operating conditions such as electric vehicles and downhole exploration, owing to their high-power density, rapid charge-discharge capability, and intrinsic self-healing behavior.[1-6] Compared with ceramic dielectric, polymer-based dielectric film offer superior flexibility and higher breakdown strength ($E_b$). Their energy storage performance usually deteriorates rapidly above 105°C because of the sharp increase in dielectric loss.[7-9] Fluorinated polyimides (FPI) are regarded as promising candidates because of their excellent thermal stability and mechanical robustness. However, their high-temperature energy storage performance remains limited by the intrinsically low dielectric constant ($\varepsilon_r$) and the marked reduction in $E_b$ induced by space-charge accumulation and electrical treeing at elevated temperatures.[10-12] Therefore, simultaneously improving $\varepsilon_r$ and $E_b$ without compromising thermal stability remains a central challenge for high-temperature polymer capacitors in practical applications.

Currently, the incorporation of high polarization inorganic nanofillers (e.g., $BaTiO_3$, $Al_2O_3$, BN) into polymer is a widely adopted approach to improve $U_d$.[13-16] However, direct blending often introduces dielectric mismatch, interfacial defects, and filler agglomeration, which cause local electric field distortion, elevate dielectric loss, increase leakage current, and ultimately reduced $E_b$ and charge-discharged efficiency ($\eta$).[17-19] To overcome these limitations, multilayer architecture have been proposed to spatially modulate $\varepsilon_r$ and $E_b$, thereby mitigating Maxwell-Wagner-Sillars (MWS) effects and homogenizing the internal field.[20-23] For example, wang et al. reported gradient-layered $BaTiO_3$ nanowire/P(VDF-HFP) nanocomposites, which exhibited a remarkable $U_d$ of 17.6 J $cm^{-3}$ and a high $\eta$ of 71.2%. The $E_b$ of the gradient-layered composites reached 510 MV $m^{-1}$, more than 1.5 times that of the single-layer films.[21] In parallel, the construction of robust hydrogen-bonding interactions has proven beneficial in increasing film densification and interfacial adhesion, thereby inhibiting electrical treeing and thermally activated carrier transport.[24] Su et al. achieved a $U_d$ of 23.64 J $cm^{-3}$ and an impressive $\eta$ of 84.2% by constructing a hydrogen-bonding interactions between PVDF and xylitol to achieve the superior energy storage performance.[29]

Here, we propose a thickness-direction functional decoupling strategy to mitigate the $\varepsilon_r$-$E_b$ trade-off in high-temperature FPI dielectrics. The central hypothesis is that platelet $KNbO_3$-FPI film as middle functional layer and cellulose-FPI film as outer layers. $KNbO_3$ exhibits strong polarization capability, and its platelet morphology favors in-plane alignment and interfacial continuity, thereby enabling controllable polarization at low filler loading. Meanwhile, cellulose provides abundant surface hydroxyl (-OH) groups that establish a dense hydrogen-bonding interactions and a micro-reinforcing skeleton within the polymer matrix with its high specific surface area and aspect ratio.[25-27] It contributes to enhanced mechanical strength, while moderately increasing $\varepsilon_r$ through interfacial polarization. As a result, the multilayer cellulose-FPI film regulates interfacial polarization relaxation, reduces local electric-field distortion, and achieves concurrent improvements in $\varepsilon_r$ and $E_b$. Consequently, the optimized 0.5 wt% cellulose-FPI 3L film delivers the $U_d$ of 9.93 and 4.53 J $cm^{-3}$ at 150 and 200°C, respectively, at 100 Hz, while maintaining a $\eta \geqslant 90\%$. The multilayer cellulose-FPI film provides a practical route for alleviating electric field distortion arising from inorganic-organic interfacial incompatibility.

## 2. Results and discussion

**Fig. S2** illustrates the synthesis route of FPI, which was prepared via the polycondensation of HFBAPP and 6FDA. **Fig. 1** illustrates the design rationale and proposed working hypothesis of the cellulose-FPI 3L film. In the upper and lower layers, cellulose forms a hydrogen-bonding interactions with FPI, which restricts polymer chain motion. In the middle layer, platelet $KNbO_3$ is preferentially aligned within the FPI matrix, contributing to enhanced polarization while impeding carrier migration. The XRD Rietveld refinement results confirm that the crystal structure of $KNbO_3$ is consistent with that of orthorhombic $KNbO_3$ (**Fig. S3a**). SEM images further reveal that $KNbO_3$ exhibits a stacked platelet-like morphology, cellulose shows a typical fibrous structure (**Fig. S3b and S3c**). FTIR spectroscopy was used to characterize the structure of the samples. Pristine cellulose and activated cellulose all exhibit typical cellulose absorption bands (**Fig. S4**). Characteristic peaks at 3200-3600 $cm^{-1}$, 2900 $cm^{-1}$, and 1000-1160 $cm^{-1}$, which are assigned to -OH stretching vibrations, C-H stretching vibrations, and C-O/C-O-C stretching vibrations, respectively.[27] XPS was used to analyze the changes in the surface chemical environment of cellulose before and after ECH activation. In the C 1s spectra, cellulose and activated cellulose all show the characteristic peaks of cellulose, including the C-C/C-H peak at around 284.8 eV and the C-O/C-O-C peak at around 286.4 eV. After ECH activation, the relative area of the C-O/C-O-C component decreases, indicating a change in the chemical environment of C-O/C-O-C. Meanwhile, the O 1s peak of activated cellulose slightly shifts toward higher binding energy and becomes broader compared with cellulose. These results indicate that ECH modification alters the cellulose chemical environment while preserving hydroxyl groups for interaction with FPI (**Fig. S5**). Moreover, activated cellulose exhibits a high thermal decomposition temperature, with a 5% weight-loss decomposition temperature of 315 °C, indicating its potential for high-temperature applications (**Fig. S6**).

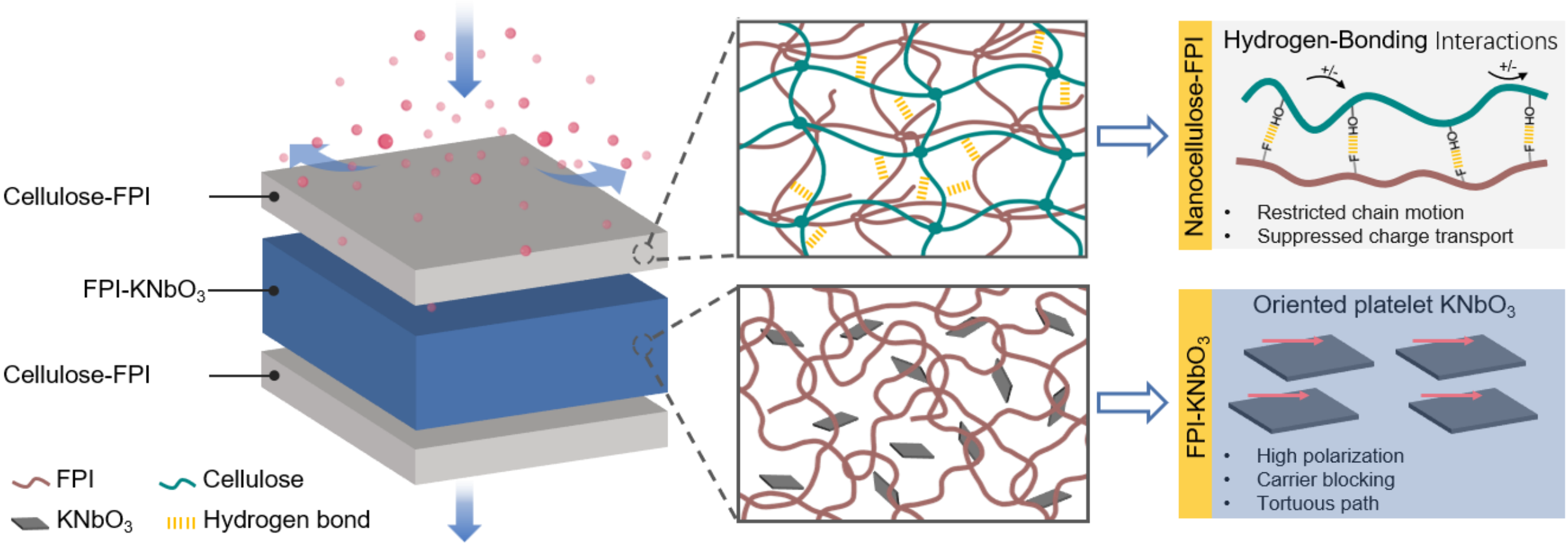

Fig. 1 Schematic illustration of the FPI-based film capacitor.

The morphology and thickness of the film were characterized using scanning electron microscopy (SEM). Both the pure FPI and 0.5 wt% cellulose-FPI film exhibit surfaces free of obvious pores, cracks, or defects, indicating dense and homogeneous morphologies. Cross-sectional SEM images (**Figs. 2a-c, S7**) were further obtained to determine the film thickness, which is consistent with the thickness used in *D-E* loop tests. The results reveal that the thickness of the FPI, 0.5 wt% cellulose-FPI L, 2L, and 3L are approximately 9 μm, 5 μm, 9 μm, and 14 μm, respectively. For the 0.5 wt% cellulose-FPI L, 2L and 3L, the interlayer interfaces are continuous without visible delamination or penetrating defects, suggesting that the layer-by-layer stacking process did not compromise the overall compactness of the film. EDS elemental mappings revealed the uniform distribution of $KNbO_3$ within the $KNbO_3$/FPI layer (Fig. S8). Furthermore, normalized Fourier transform infrared (FTIR) spectra of the film confirm that the characteristic imide peaks of FPI are preserved after the incorporation of cellulose and $KNbO_3$. These include the symmetric C=O stretching vibration at around 1786 $cm^{-1}$, the asymmetric C=O stretching at 1727 $cm^{-1}$, the C-N stretching at 1378 $cm^{-1}$, and the C=O bending vibration near 723 $cm^{-1}$.[28] Notably, the symmetric C=O stretching peak of the cellulose-FPI film exhibits a slight intensity variation compared with pristine FPI (**Fig. 2d**). Solid-state $^{19}F$ NMR spectra **(Fig. 2e)** show a slight shift in the characteristic $-CF_3$ peak of FPI after the incorporation of cellulose, indicating a change in the local chemical environment of the fluorinated segments. It may be associated with hydrogen-bonding interactions between the carbonyl groups of FPI and the hydroxyl groups of cellulose.

Differential scanning calorimetry (DSC) was performed to probe chain-segment dynamics (**Fig. 2f**). 0.5 wt% cellulose-FPI L, 2L and 3L show elevated glass transition temperatures ($T_g$) compared with pristine FPI, attributable to strengthened interactions between cellulose and the FPI that restrict segmental mobility. For 0.5 wt% cellulose FPI L and 2L, fewer interfaces combined with more intimate mixing merge the thermal transitions into a single DSC peak. By contrast, the additional interfaces in 3L render the contributions of individual layers more distinguishable, allowing two $T_g$ features to be resolved, corresponding to the cellulose-FPI and $KNbO_3$-FPI components. Thermogravimetric analysis (TGA) results show that the FPI, 0.5 wt% cellulose-FPI L, 2L and 3L film exhibit good thermal decomposition stability. Specifically, their weight loss remains below 5 wt% before the rapid decomposition temperature of 500℃ (**Fig. S9**). As shown in **Fig. 2g**, the Tauc plots derived from UV-vis absorption spectra indicate that the optical bandgap of the 0.5 cellulose-FPI L film is 3.73 eV, which is higher than that of pristine FPI at 3.25 eV. Furthermore, the $DMol^3$ calculation results show that the LUMO level of the cellulose-FPI L system slightly increases from -3.68 to -3.60 eV, while the HOMO level decreases from -5.93 to -6.00 eV compared with pristine FPI. It indicated that the interaction between cellulose and FPI increases the energy barriers for electron injection and hole excitation (**Fig. 2h**). The electrostatic potential distribution further suggests possible local charge redistribution at the cellulose and FPI interface. Meanwhile, the binding energy between cellulose and FPI is -42 kJ $mol^{-1}$, indicating the presence of interfacial interactions between cellulose and FPI (**Figs. 2i and S10**).

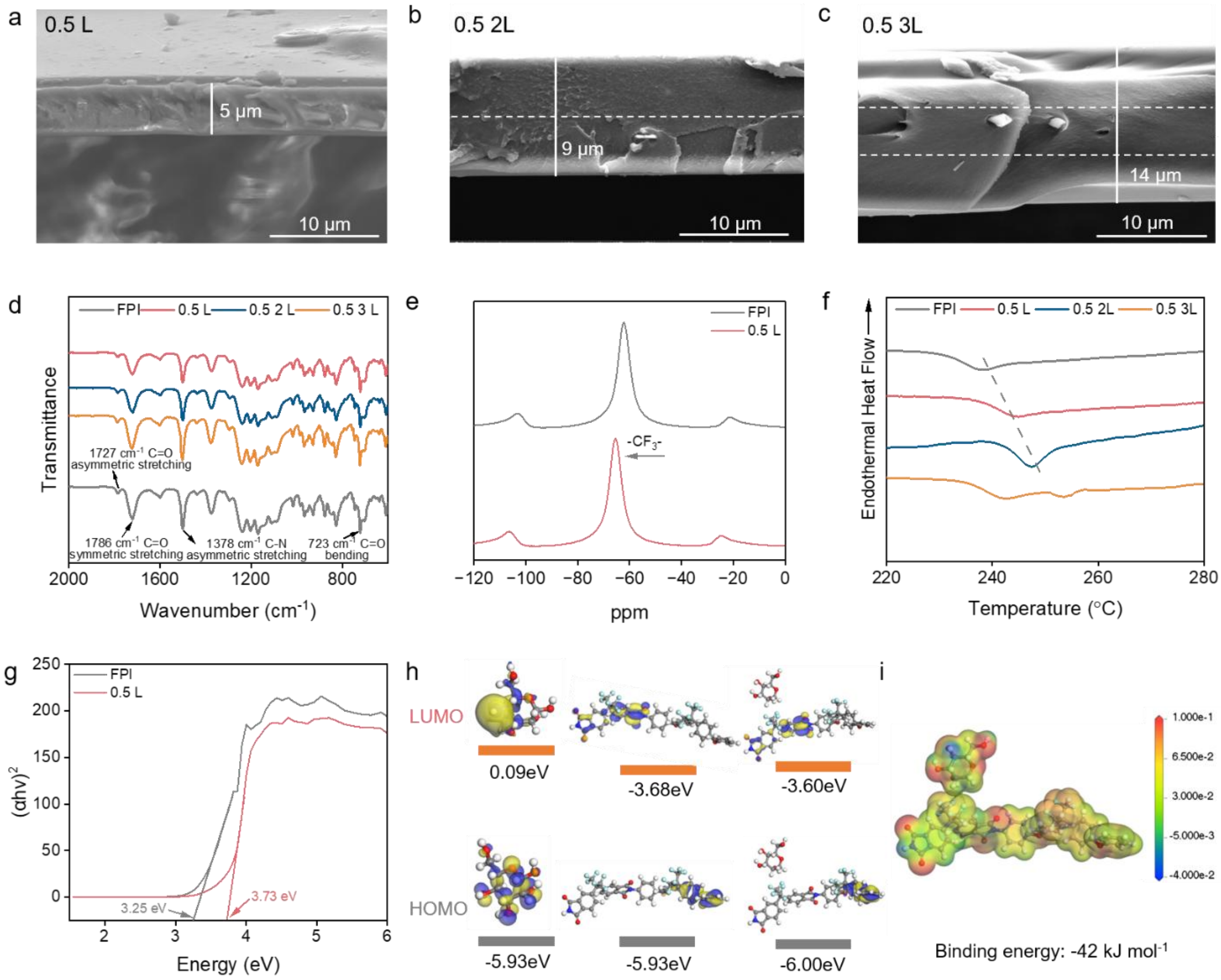

Fig. 2 SEM cross-section images of (a) 0.5 wt% cellulose-FPI L, (b) 0.5 wt% cellulose-FPI 2L and (c) 0.5 wt% cellulose-FPI 3L. (d) FTIR spectra of FPI and cellulose-FPI film with different cellulose layer structures. (e) $^{19}F$ NMR spectra of FPI and 0.5 wt% cellulose-FPI L. (f) DSC curves of FPI and cellulose-FPI film with different cellulose layer structures. (g) Tauc plots derived from UV-vis absorption spectra of FPI and 0.5 wt% cellulose-FPI L. (h) LUMO and HOMO energy of cellulose, FPI and cellulose-FPI L calculated using the $DMol^3$ module. (i) Electrostatic potential and binding energy of cellulose-FPI L was calculated using $DMol^3$.

To systematically evaluate the dielectric properties of the film, the frequency-dependent $\varepsilon_r$ and dielectric loss ($\tan\delta$) of various composite film were measured (**Fig. 3a**). The result indicates that the 0.5 wt% cellulose-FPI-3L composite exhibits excellent dielectric performance with a $\varepsilon_r$ of 6.83 at the measured frequency, significantly higher than that of pristine FPI film (2.05). On the one hand, the enhancement of the dielectric constant is mainly attributed to the abundant polar hydroxyl groups on the linear $\beta$-1,4-glycosidic backbone of cellulose. These hydroxyl groups can form weak hydrogen-bonding interactions with the carbonyl groups of FPI. Under an applied electric field, the polar groups undergo orientational polarization.[26, 29] The dielectric loss of pristine FPI, 0.25 wt% cellulose-FPI L, 0.5 wt% cellulose-FPI L and 1 wt% cellulose-FPI L composite film remains below 0.005 at $10^3$ Hz, suggesting that the incorporation of a low cellulose content does not introduce additional dielectric dissipation. [28] By contrast, the dielectric loss of 0.5 wt% cellulose-FPI 2L and 0.5 wt% cellulose-FPI 3L increases to 0.006, implying that the extra dissipation predominantly arises from interlayer interfacial-polarization relaxation. The dielectric properties at high-temperatures are critically important for energy storage applications. The $\varepsilon_r$ and $\tan\delta$ of the film exhibit high overall stability across a broad temperature range of 35-200°C (**Fig. 3b**), meeting the operational requirements of energy storage devices under high-temperature condition. The dielectric loss increases with rising temperature due to the reduced relaxation time of polymer molecular chains in high-temperature environments, which contributes to enhanced $\tan\delta$.[30] Nevertheless, the cellulose-FPI composite maintains low $\tan\delta$ even at elevated temperatures. This can be attributed to the dense and robust intermolecular hydrogen bonding interactions formed between cellulose and FPI, which significantly restricts the segmental motion of both FPI and cellulose molecular chains.[24, 31]

In addition to the $\varepsilon_r$, the $E_b$ is another critical factor determining the energy storage density of dielectric film. $E_b$ measurements were conducted at 12 locations on the film under different temperatures (RT, 100°C, 150°C, and 200°C), and the results were fitted using the two-parameter Weibull statistical distribution to obtain the intrinsic $E_b$ (**Figs. 3c, 3d, and Fig. S11; Tab. S1**). The Weibull distribution function is expressed as

$$P(E)=1-\exp\left[-\left(\frac{E}{E_b}\right)\right]^{\beta} \qquad (Eq.\ 1)$$

where $P(E)$ is the cumulative failure probability, $E$ is the experimental breakdown strength, $E_b$ is characteristic breakdown strength, and $\beta$ is the shape parameter.[11, 32-37] It can be observed that all film exhibit $\beta>15$, indicating excellent breakdown stability. As shown in **Fig. 3e**, For the single-layer film, the $E_b$ of pristine FPI and the 0.25 wt%, 0.5 wt%, and 1 wt% cellulose-FPI film were 450, 614, 656, and 633 MV $m^{-1}$ at 150 °C, respectively, and 425, 583, 629, and 600 MV $m^{-1}$ at 200°C, respectively. Among, the 0.5 wt% cellulose-FPI film exhibited the higher $E_b$ at both temperatures. Therefore, the 0.5 wt% cellulose-FPI was adopted for multilayer analysis. Furthermore, the 0.5 wt% cellulose-FPI 3L delivers the higher $E_b$ compared with 0.5 wt% cellulose-FPI L and 0.5 wt% cellulose-FPI 2L from RT to 200°C. It exhibits a breakdown failure rate of only 8.8%, markedly lower than the 28.9% of pristine FPI. Mechanistically, cellulose effectively suppresses segmental motion of polymer chains at elevated temperatures, which inhibits charge injection and the formation of conductive pathways. In parallel, the plate-like $KNbO_3$ fillers obstruct carrier transport, further enhancing $E_b$. The incorporation of cellulose also strengthens the film mechanically and thermally. Young’s modulus further reflects a film’s resistance to elastic deformation and serves as a rapid, effective proxy for the material’s tolerance to electrostatic (Coulomb) forces.[30, 38] From the stress-strain curves (**Fig. S12**), the 0.5 wt% cellulose-FPI 3L film exhibits a modulus of 0.94 GPa, markedly higher than that of pristine FPI (0.57 GPa).

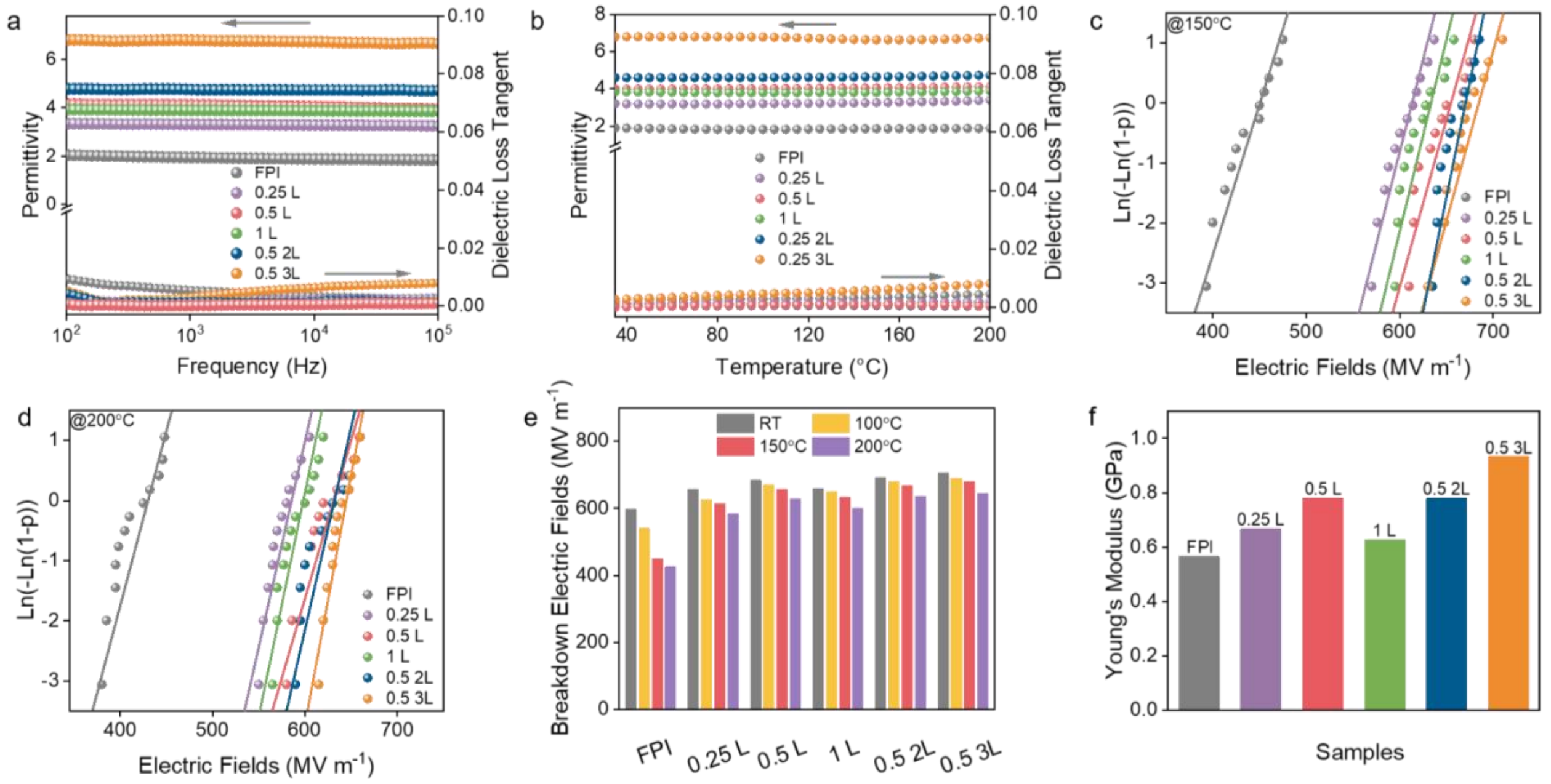

Fig. 3 (a) Frequency-dependent dielectric constant at room temperature and (b) temperature-dependent dielectric constant for FPI and cellulose-FPI film with different cellulose contents and layer structures at $10^3$ Hz. Weibull distributions of breakdown electric field at (c) 150℃ and (d) 200℃, (e) breakdown electric fields measured at RT, 100℃, 150℃ and 200℃ and (f) Young’s modulus for FPI and cellulose-FPI film with different cellulose contents and layer structures.

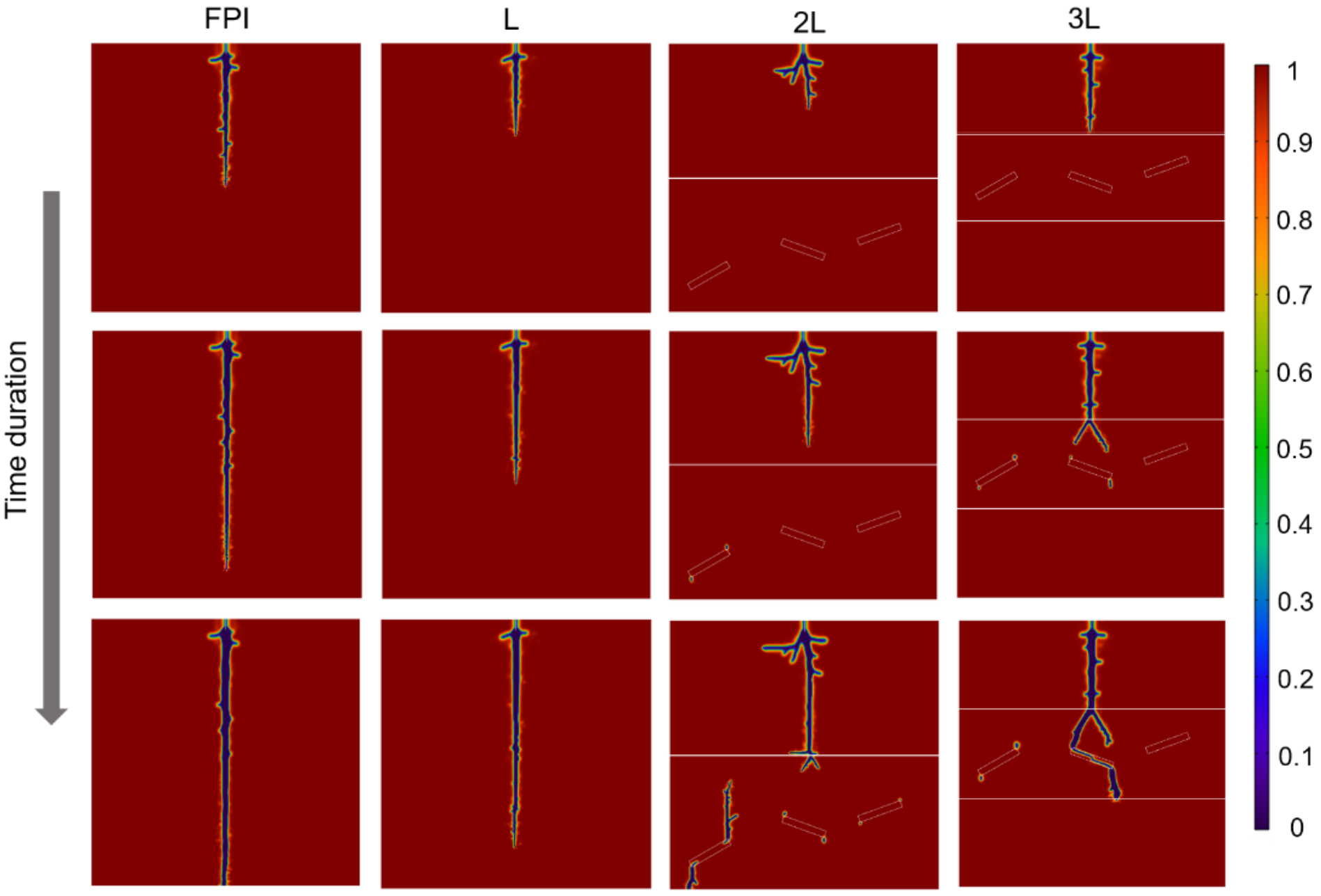

Fig. 4 Simulated electrical tree propagation path of FPI and cellulose-FPI film with different layer structures.

The phase-field simulation of film performed as shown in **Fig. 4**. The multilayer structure was simplified as continuous layers with uniform thickness, flat interfaces, and perfect interfacial bonding, without considering interfacial roughness or non-uniform filler dispersion. This idealized model was adopted to reduce computational complexity and isolate the intrinsic effect of the multilayer architecture on electrical-tree propagation. In the pristine FPI film, the channel propagates essentially along a single, normal direction and rapidly pierces the film. Upon incorporating 0.5 wt% cellulose, the cellulose phase suppresses channel advancement. For the 0.5 wt% cellulose-FPI 2L film, dielectric discontinuity at the interlayer interface induces the local field redistribution. Accordingly, the channel exhibits pronounced constriction and delay at the interface. Meanwhile, plate-like $KNbO_3$ acts as a barrier, impeding carrier transport and deflecting the propagation direction.[33, 39, 40] The 0.5 wt% cellulose-FPI 3L film exhibits a more tortuous breakdown path.

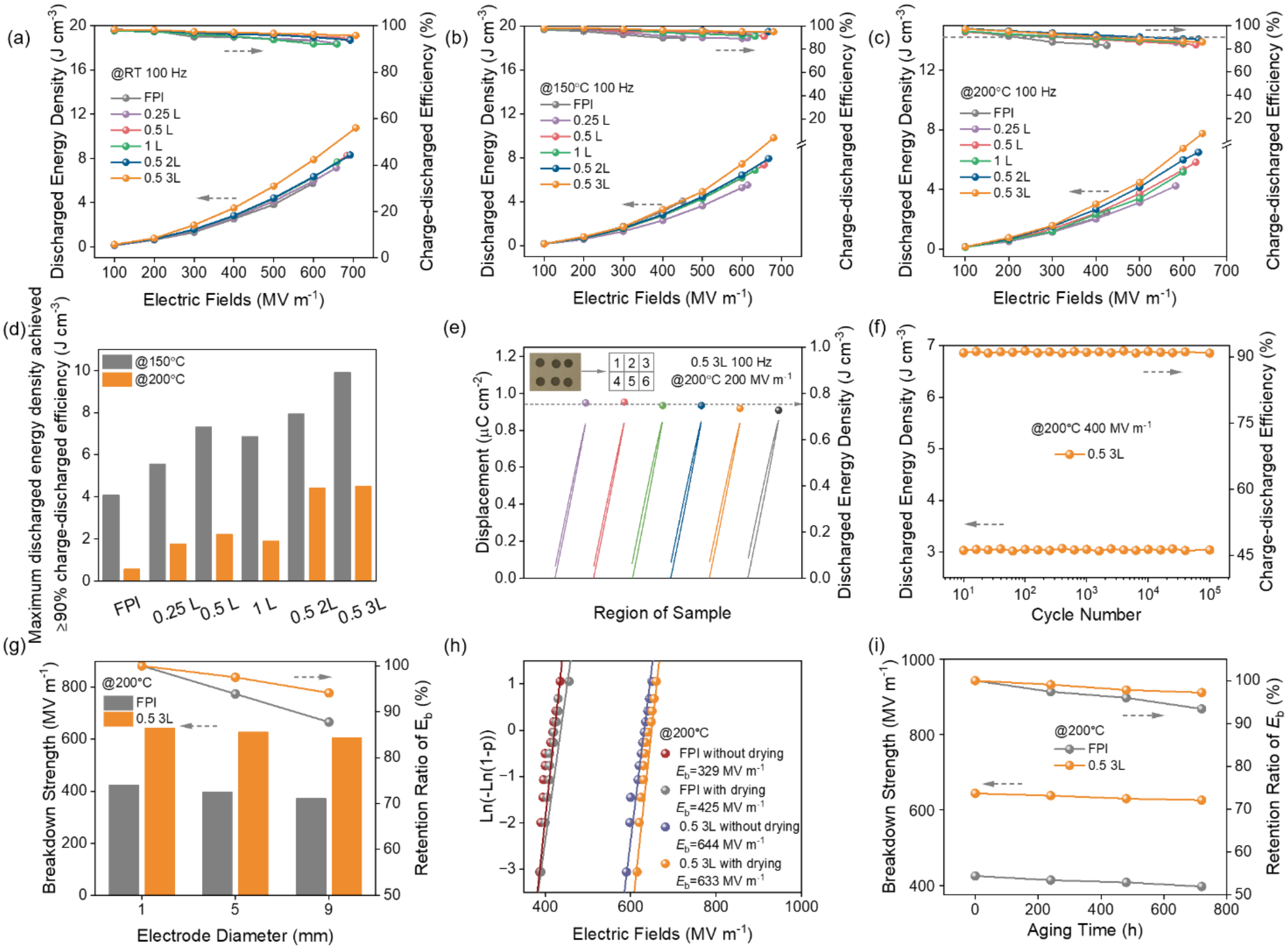

Fig. 5 Discharged energy density and charge-discharged efficiency as a function of electric field for FPI and cellulose-FPI film with different cellulose contents and layer structures at (a) 150°C and (b) 200°C. (c) Electric field-dependent current density of FPI and cellulose-FPI film with different cellulose contents and layer structures at 200°C. (d) Maximum discharged energy densities achieved by FPI and cellulose-FPI films with different cellulose contents and layer structures while maintaining a $\eta$ of ≥90% at 150 and 200°C. (e) Displacement and discharged energy density of different regions in the 0.5 wt% cellulose-FPI 3L at 200°C. (f) $U_d$ and $\eta$ of the 0.5 wt% cellulose-FPI 3L with cycle number at 200°C. (g) breakdown strength and its retention ratio for different electrode diameters, (h) breakdown strength before and after drying and (i) breakdown strength as a function of aging time at 200°C for FPI and 0.5 wt% cellulose-FPI 3L.

The energy density was obtained by integrating the discharge branch of the *D-E* loop according to formula

$$U_{\mathrm{d}} = \int E \mathrm{d}D \qquad (Eq.\ 2)$$

Where $U_d$ is discharged energy density, $E$ is electric field and $D$ is displacement. Further, unipolar

*D-E* measurements were conducted to evaluate the storage performance of FPI and cellulose-FPI film (**Figs. S13-S20**). Relative to pristine FPI, the 0.5 wt% cellulose-FPI L film exhibits a narrower *D-E* loop and lower remanent polarization, indicative of reduced hysteresis loss. The 0.5 wt% cellulose-FPI L film exhibited a higher $U_d$ than the other single-layer film at different temperatures under 100 Hz. For example, at 200°C, the $U_d$ of pristine FPI and the 0.25 wt%, 0.5 wt%, and 1 wt% cellulose-FPI L film were 2.47, 4.24, 5.83, and 5.17 J $cm^{-3}$, respectively. Furthermore, the 0.5 wt% cellulose-FPI 3L film exhibited a further increase in $U_d$ compared with the 0.5 wt% cellulose-FPI L and 2L films at different temperatures, reaching 7.76 J $cm^{-3}$ at 200°C (**Figs. 5a-b, S21 and S22**). At an electric field of 600 MV $m^{-1}$, the $\eta$ of the 0.5 wt% cellulose-FPI L, 0.5 wt% cellulose-FPI 2L and 0.5 wt% cellulose-FPI 3L film were 84%, 89%, and 86%, respectively. The slight decrease in the $\eta$ of the trilayer film may be attributed to increased polarization loss arising from the additional interfaces. **Fig. 5c** presents the leakage current density-electric field curves of the film at 200°C. The cellulose film exhibit lower leakage current densities than pristine FPI, with the 0.5 wt% cellulose-FPI 2L film showing the lowest value, consistent with its highest charge-discharge efficiency. The leakage-current data were further fitted using the hopping conduction model:

$$J(E,T)=2nedv \exp\left(-\frac{\mathrm{W}}{\mathrm{k_B T}}\right)\sinh\left(\frac{deE}{2k_{\mathrm{B}}T}\right) \qquad (Eq.\ 3)$$

where $n$ is the carrier concentration, $T$ is the absolute temperature, $d$ is the hopping distance, $v$ is the attempt-to-escape frequency, $W$ is the activation energy, $K_B$ is the Boltzmann constant, and $e$ is the elementary charge.[28] The 0.5 wt% cellulose-FPI 2L film exhibits the shortest hopping distance (0.86 nm), indicating that multilayer cellulose can modify the field-assisted hopping transport of charge carriers.

When charge-discharged efficiency of film is compared at $\eta \geqslant 90\%$ (**Fig. 5d**), the 0.5 wt% cellulose-FPI 3L film delivers the highest energy density compared with pristine FPI at elevated temperatures (9.93 J $cm^{-3}$ at 150°C and 4.53 J $cm^{-3}$ at 200°C measured at 100 Hz). Reducing the frequency to 10 Hz, the film increases polarization and loss compared with 100 Hz, leading to lower efficiency (**Fig. S23**). For example, the 0.5 wt% cellulose-FPI 3L exhibits $U_d$ of 4.56 J $cm^{-3}$ with 70% of $\eta$ at 10 Hz. Low-frequency degradation is mainly caused by the full activation of slow polarization, especially interfacial polarization, as well as enhanced relaxation and conduction losses. Furthermore, *D-E* loops collected from six distinct regions of the 0.5 wt% cellulose-FPI 3L film at 100 Hz, 200°C when at an applied electric field is 200 MV $m^{-1}$ (**Fig. 5e**). It showed excellent spatial uniformity and stability with the energy density consistently maintained at 0.94 J $cm^{-3}$. Meanwhile, long-term stability tests were conducted on 0.5 wt% cellulose-FPI 3L at 200°C and 400 MV $m^{-1}$, demonstrating stable energy-storage performance over $10^5$ charge-discharged cycles (**Fig. 5f**). To further evaluate device reliability, electrode area scaling tests were performed on the 0.5 wt% cellulose-FPI 3L film by increasing the electrode diameter from 1 mm to 9 mm. The 0.5 wt% cellulose-FPI 3L film still exhibited a breakdown strength retention of 94.1%, indicating good breakdown stability under enlarged electrode area (**Figs. 5g and S24**). Furthermore, breakdown tests conducted at 200°C after moisture exposure revealed only slight changes in the $E_b$ values of both FPI and 0.5 wt% cellulose-FPI 3L film. (**Fig. 5h**), indicating the promising potential of the film for practical applications in humidity-sensitive electronic and electrical devices (**Fig. 5h**). In addition, aging breakdown tests were performed on FPI and 0.5 wt% cellulose-FPI 3L film at 200°C (**Figs. 5i and S25**). The 0.5 wt% cellulose-FPI 3L film maintained a higher breakdown strength retention ratio (97.2%) than that of FPI (93.4%), indicating its superior stability during high-temperature aging.

Further, we evaluated the energy storage performance of 0.5 wt% cellulose-FPI 3L film at 150°C and 200°C ($\eta \geqslant 90\%$) (**Fig. 6**). The results show that the performance of 0.5 wt% cellulose-FPI 3L film outperforms most inorganic-organic composite and all-organic film.[30, 32, 33, 41-53] This strategy provides a promising pathway for next-generation energy storage application under extreme condition.

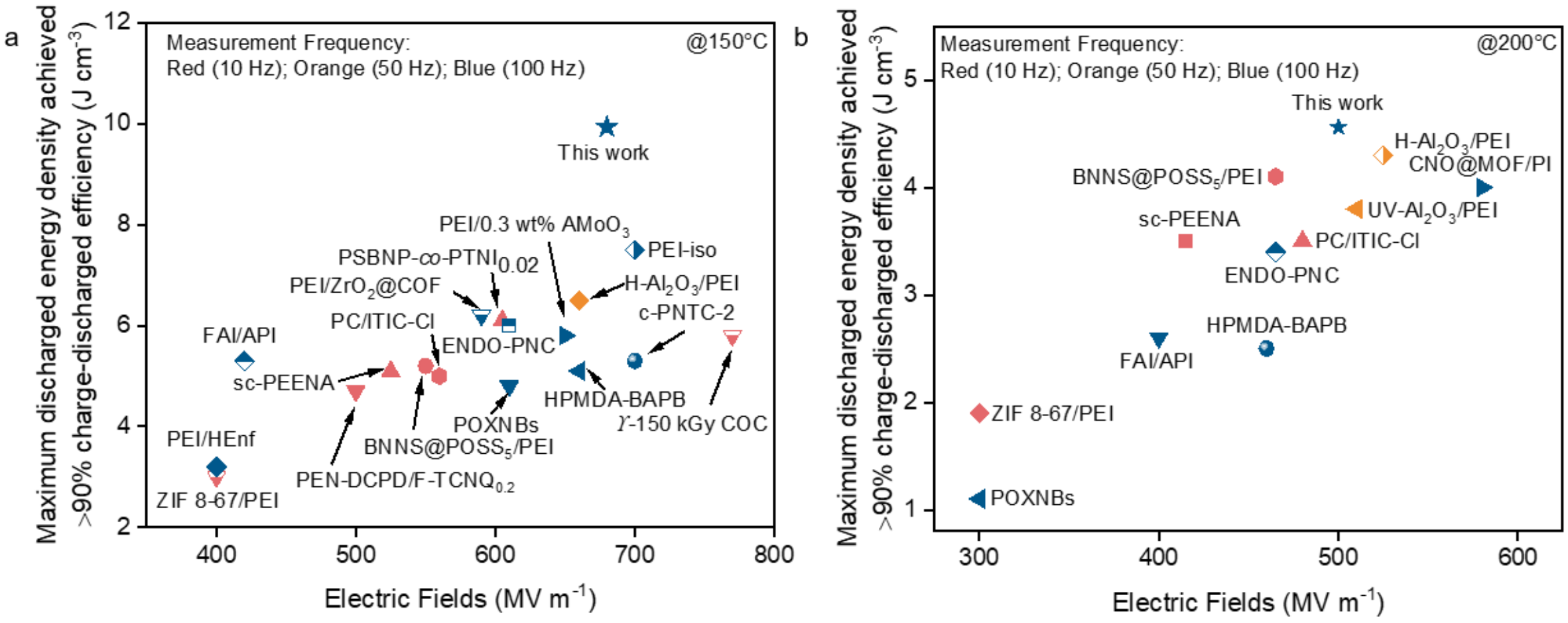

Fig. 6 Energy storage performance comparison of the high-temperature dielectric film at (a) 150°C and (b) 200°C.

# 3. Conclusion

The optimized trilayer film exhibits markedly improved high-temperature energy storage performance, delivering discharged energy densities of 9.93 J $cm^{-3}$ at 150°C and 4.53 J $cm^{-3}$ at 200°C, while maintaining charge-discharged efficiency $\geqslant$ 90% at 100 Hz. This strategy effectively decouples the trade-off between permittivity and breakdown strength in capacitive energy storage with multi-dimensional engineering. Specifically, the hydrogen bonded interactions from cellulose and FPI provides mechanical reinforcement, thereby alleviating interfacial polarization loss and delaying electrical-tree propagation. Meanwhile, $KNbO_3$ enhances dielectric polarization. The synergistic trilayer architecture provides an effective strategy for developing high-performance dielectric energy storage film.

## CRediT authorship contribution statement

Yao Su: Writing & editing, Visualization, Data curation, Conceptualization. Xin Yang: Supervision. Yongbo Fan: Investigation, Data curation, review & editing. Weijia Wang: review & editing, Supervision, Funding acquisition. Huiqing Fan: review & editing, Visualization, Validation, Investigation, Funding acquisition.

## Supporting Information

Supporting Information is available from the authors on reasonable request.

## Declaration of Competing Interest

The authors affirm that they have no competing financial interests or personal connections that could have influenced the research presented in this paper.

## Data Availability Statement

The data that support the findings of this study are available from the corresponding author upon reasonable request.

## Acknowledgements

This work was supported by the National Nature Science Foundation of China (52372125 and 52333009), the National Key Research and Development Project (2020YFC1521900 and 2020YFC1521904), the Shaanxi Provincial Science Foundation (2021GXLH-01-11), the Yulin Project (YLKG-2022-11), the 111 Program (B08040) of MOE of China, the Fundamental Research Funds for the Central Universities (D5000230071). We also wish to acknowledge the Analytical &

Testing Center of Northwestern Polytechnical University.